# Fraud Detection in a Pharmaceutical Company Using a Multi-Source Machine-Learning Framework

**Fatemeh Ghaesemi Nejad, Babak Teimourpour*, Shayan Rokhva**

Department of Information Technology, Faculty of Industrial & Systems Engineering, Tarbiat Modares University, Tehran, Iran

## Abstract

Fraudulent field-visit reporting can increase operating costs, distort performance indicators, and weaken managerial decisions in pharmaceutical companies. This study develops and evaluates a multi-source, user-level anomaly-detection framework using real operational data from 109 field representatives of a leading pharmaceutical company in Iran. Candidate indicators were initially defined with expert and managerial input and constructed from field-visit, organizational transportation, device-application, and mock-location records. Twenty candidate features were screened for near-constant behavior and redundancy, resulting in a final set of 17 features. An Isolation Forest model was then used to rank users by anomalous behavior. Under the primary contamination setting of 0.10, 11 of 109 users (10.09%) were flagged for further investigation. Sensitivity analysis across contamination values from 0.05 to 0.15 showed that six users were flagged under all five settings and three additional users under four settings. Subsequent managerial and operational review confirmed fraudulent activity in 9 of the 11 flagged cases, corresponding to an expert confirmation rate of 81.82% among reviewed alerts. The confirmed cases included manipulation of transportation and location evidence and coordinated fraud across operational systems. The findings support the use of unsupervised machine learning as a screening and prioritization mechanism rather than an automatic fraud verdict, enabling focused human investigation and more efficient use of organizational control resources.

## 1. Introduction

Digital systems have changed how organizations monitor field activities. Customer relationship management platforms, mobile applications, geolocation services, enterprise systems, and transportation platforms now record activities that were previously difficult to verify. These records support performance evaluation, incentive calculation, sales planning, resource allocation, and managerial decisions. Their value, however, depends on whether the recorded activity reflects what actually happened.

This issue is particularly important in pharmaceutical companies, where field representatives maintain relationships with physicians, pharmacies, hospitals, and other healthcare-related customers. Visit records are often treated as evidence of market coverage and employee performance. Fabricated or manipulated visits may therefore lead not only to inappropriate transportation or incentive payments, but also to distorted key performance indicators, missed commercial opportunities, and unreliable operational data.

Fraud in organizations is not always visible through a single abnormal record. It can evolve as employees learn how controls operate and may involve several actions that appear reasonable when viewed separately (Davis & Pesch, 2013; Petrucelli, 2013). Employee fraud is also related to perceived opportunity and organizational monitoring (Lin et al., 2022). Consequently, fixed rules can support initial control but may be insufficient when suspicious behavior is distributed across several operational systems.

Anomaly detection provides a useful screening mechanism for this setting because it can identify users whose combined behavioral patterns differ from the majority without requiring a complete set of fraud labels. However, an anomaly is not equivalent to fraud. Legitimate operational variation and technical irregularities can also produce unusual observations. For this reason, model outputs should be interpreted as priorities for investigation and combined with organizational evidence and human review.

The company examined in this study used digital systems for field visits and transportation, while investigation of suspicious activity still required substantial manual cross-checking. This study therefore asks: How can expert-informed feature engineering and multi-source unsupervised anomaly detection support the identification and prioritization of potentially fraudulent field activity for subsequent managerial validation?

This study makes four contributions. First, it translates expert and managerial knowledge into user-level behavioral indicators derived from multiple operational systems. Second, it applies data-driven feature screening and Isolation Forest to prioritize anomalous field representatives in a setting with limited labeled fraud data. Third, it evaluates the stability of the detected cases across several contamination settings. Fourth, it links model output to organizational validation: 9 of the 11 users flagged under the primary setting were subsequently confirmed as fraudulent after further investigation.

# 2. Related Work

## 2.1 Fraud as a Behavioral and Organizational Anomaly

Fraud research has traditionally focused on banking, accounting, insurance, and cybersecurity, but organizational fraud also includes false reporting, manipulation of operational records, circumvention of controls, and misuse of organizational resources. Davis and Pesch (2013) show that fraud can develop dynamically inside organizations, while Lin et al. (2022) emphasize employee-level motives and perceived control. Petrucelli (2013) similarly argues that fraud should be understood in relation to human behavior and the opportunities created by organizational processes.

In field operations, suspicious behavior may not be evident from individual raw records. Feature engineering can transform operational data into indicators that summarize activity frequency, mobility, transportation behavior, device characteristics, and location-related events. Such representations make it possible to examine combinations of behavior that would be difficult to identify from isolated variables and provide a suitable basis for anomaly-detection methods.

## 2.2 Machine Learning and Behavioral Anomaly Detection

Machine-learning methods can learn or characterize dominant patterns in data and identify deviations that are difficult to represent through fixed rules (Black et al., 2023). Employee-level behavioral monitoring has been investigated in several settings. Akpinar et al. (2021) used support vector machines to identify unusual employee computer behavior, while Soh et al. (2019) combined temporal employee profiling with sentiment and network information for insider-threat detection. Le and Zincir-Heywood (2021) showed that unsupervised ensembles can detect rare malicious behavior when ground truth is limited, and Racherache et al. (2023) demonstrated the value of user profiling for insider-threat detection.

Isolation Forest is particularly relevant when confirmed labels are scarce because it detects anomalies by recursively isolating observations rather than learning a supervised fraud boundary (Liu et al., 2008). Observations that can be isolated with shorter average path lengths are considered more anomalous. This property makes the method suitable for screening small operational populations in which fraud is expected to be uncommon and complete labels are unavailable.

## 2.3 Fraud Detection in Organizational Processes

Process-oriented studies examine fraud and anomaly as deviations in how activities are executed rather than only as abnormal transactions. Sarno et al. (2020) combined process mining and fuzzy association rules to identify anomalous business-process behavior, while Domashova et al. (2022) applied machine-learning methods to suspicious employee activities in a credit institution. Related work has also emphasized sequential behavior and employee-level activity patterns (Sharma et al., 2020). Together, these studies support the use of operational features and behavioral representations for identifying cases that warrant further investigation.

### 2.4 Explainability and Human-in-the-Loop Review

Explainability is especially important when anomaly-detection results concern employees. A numerical anomaly score alone provides limited support for organizational action. Reviews of explainable machine learning and anomaly explanation emphasize the need to connect model outputs to understandable evidence (Burkart & Huber, 2021; Yepmo et al., 2022). In organizational fraud screening, this implies separating model-based prioritization from the final fraud determination: the model identifies unusual cases, while managers and domain experts evaluate the operational evidence before any conclusion is reached.

## 3. Methodology

### 3.1 Research Design and Organizational Context

This study follows an applied case-study design using real field-operation data from a leading pharmaceutical company in Iran. For confidentiality, the company name, employee identities, internal software names, transportation-service names, and operational identifiers are not disclosed. The analytical population consisted of 109 field representatives. The objective was not to train a supervised fraud classifier, because complete fraud labels were not available at model-development time. Instead, the study used unsupervised anomaly detection to prioritize users whose combined operational behavior differed from the dominant population pattern, followed by managerial and operational validation of flagged cases.

Candidate indicators were initially proposed using expert and managerial knowledge of field operations and known control concerns. The role of expert input at this stage was to define potentially informative behavioral dimensions; the subsequent feature-screening and anomaly-detection stages were data driven. Figure 1 summarizes the complete workflow.

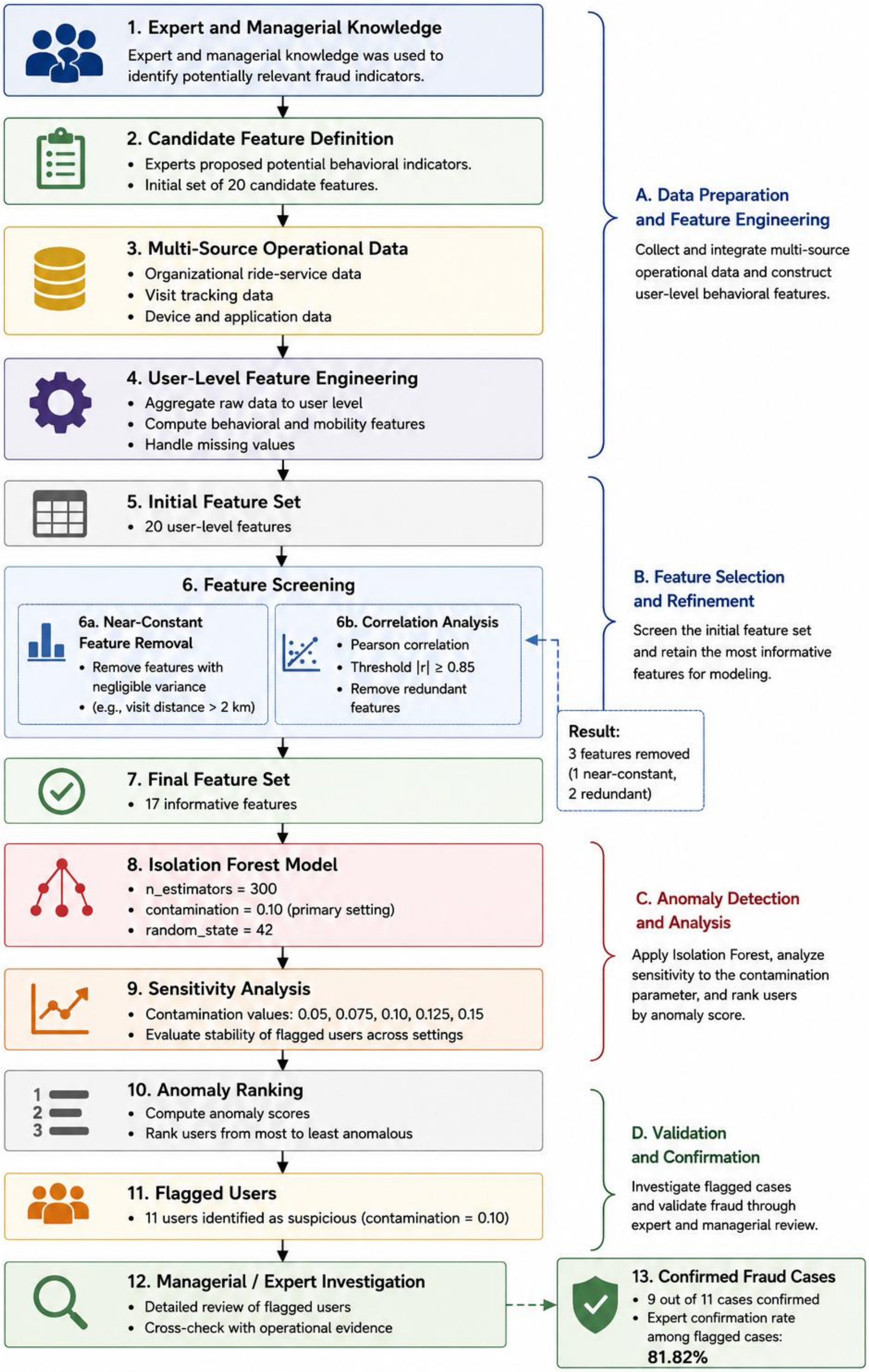

Figure 1. Overview of the research workflow for multi-source field-activity anomaly detection and validation.

*Figure 1. Overview of the research workflow, from expert-informed candidate feature definition and multi-source data integration to feature screening, Isolation Forest analysis, sensitivity analysis, and managerial validation.*

## 3.2 Data Sources and User-Level Dataset Construction

The study used operational data collected from multiple organizational systems involved in field activities. Four data domains were used: field visits, organizational transportation, device applications, and location-related records. The sources were integrated at the employee level to construct one analytical record per representative.

Field-visit data described the frequency and diversity of reported activities, including total visit volume, daily and monthly activity, number of distinct visited centers, unusual visit times, and distance-related flags. Transportation data described use of organizational ride services, including trip frequency, average cost, non-economy ride usage, repeated use of the same driver, and indicators of implausible time-speed relationships. Device-related data summarized the number and diversity of installed applications and the presence of applications associated with location manipulation. Location-related records were generated by the field-visit system when mock-location activity was detected and captured both the number of detections and the number of days on which such activity occurred.

Because the internal mechanism used by the field-visit system to identify mock-location activity was not transparent to the researchers and could not be independently validated, these detections were not considered definitive evidence of location manipulation. In addition, potential GPS inaccuracies and connectivity disruptions in the operational environment could affect location-related records. Therefore, mock-location detections were treated only as behavioral flags and were evaluated in combination with other operational indicators rather than being used as standalone evidence of fraud.

After aggregation, the analytical dataset contained 109 users and 20 candidate user-level features. No missing values were present in the resulting feature matrix. Importantly, the raw mock-location information was not treated as a fraud label; it was one of several behavioral indicators included in the anomaly-detection feature space.

## 3.3 Feature Engineering and Data-Driven Feature Screening

The initial 20 features were designed to represent complementary aspects of field behavior. Before model fitting, the feature set was screened to reduce uninformative and redundant variables. First, near-constant features were examined. The distance-over-2-km visit flag was positive for 108 of 109 users (99.08%) and therefore provided almost no discrimination across employees; it was removed from the model feature set.

Second, pairwise Pearson correlations were examined to identify strongly redundant continuous features. Three high correlations were observed: application count versus unique application count ($r = 0.973$), monthly visit average versus monthly unique-center activity ($r = 0.954$), and monthly visit average versus daily visit average ($r = 0.856$). To avoid retaining multiple variables carrying largely overlapping information, total application count and monthly visit average were removed while their more interpretable counterparts were retained. This screening reduced the feature set from 20 to 17 variables.

$$r(X,Y) = Cov(X,Y) / (\sigma X \, \sigma Y)$$

The final feature set retained visit volume and diversity, daily visit activity, unusual visit-time behavior, transportation frequency and cost, non-economy ride use, repeated-driver behavior, time-speed irregularities, application diversity, presence of a location-spoofing application, and the frequency and persistence of mock-location detections.

## 3.4 Isolation Forest Anomaly Detection

Isolation Forest was selected because the study did not have complete fraud labels for all 109 users and therefore required an unsupervised screening method. The model was fitted using the 17-feature user-level dataset with 300 isolation trees, a random state of 42 for reproducibility, and a primary contamination setting of 0.10. The contamination parameter specifies the expected proportion of observations to be treated as anomalous when defining the model decision threshold; it should therefore be interpreted as a screening setting rather than an estimated fraud prevalence.

Conceptually, Isolation Forest assigns greater anomaly to observations that require fewer random partitions to become isolated. The original Isolation Forest anomaly score can be expressed as (Liu et al., 2008):

$$s(x,n) = 2^{(-E[h(x)] / c(n))}$$

where $E[h(x)]$ is the expected path length of observation $x$ across the isolation trees and $c(n)$ is the average path length expected for a sample of size $n$. In the present analysis, users were ranked using the signed model decision output transformed so that larger positive values indicated greater anomaly. Cases above the decision boundary were flagged for further review; the score itself was not interpreted as proof of fraud.

### 3.5 Sensitivity Analysis

Because the number of flagged observations depends on the contamination setting, the model was re-estimated using contamination values of 0.05, 0.075, 0.10, 0.125, and 0.15. For each user, the number of settings in which the user was flagged was recorded. This analysis was used to distinguish cases that were consistently anomalous from cases whose classification depended more strongly on the selected threshold.

### 3.6 Managerial and Expert Validation

The 11 users flagged under the primary contamination setting of 0.10 were referred for deeper managerial and operational review. Validation considered the available visit, transportation, device, and location-related evidence and, where required, additional organizational follow-up. A flagged case was considered confirmed only when the subsequent investigation provided sufficient supporting evidence of fraudulent field activity. The model output was therefore used to prioritize investigation, not to assign guilt automatically.

Because the non-flagged users were not exhaustively investigated and a complete population-level ground truth was unavailable, conventional supervised-classification measures such as accuracy, recall, specificity, or model precision were not reported. Instead, the study reports the expert confirmation rate among reviewed flagged cases:

$$\textit{Expert Confirmation Rate} = (\textit{Confirmed fraud among reviewed flagged cases} / \textit{Reviewed flagged cases}) \times 100$$

## 4. Results and Discussion

### 4.1 Isolation Forest Screening Results

Using the final set of 17 features, the Isolation Forest model identified 11 of the 109 field representatives as anomalous under the primary contamination setting of 0.10, corresponding to 10.09% of the analyzed users. Figure 2 ranks all users by anomaly score. The highest-ranked cases were clearly separated from the decision boundary, while several lower-ranked flagged cases were closer to the threshold. This pattern supports treating anomaly score as a prioritization measure rather than a binary fraud conclusion.

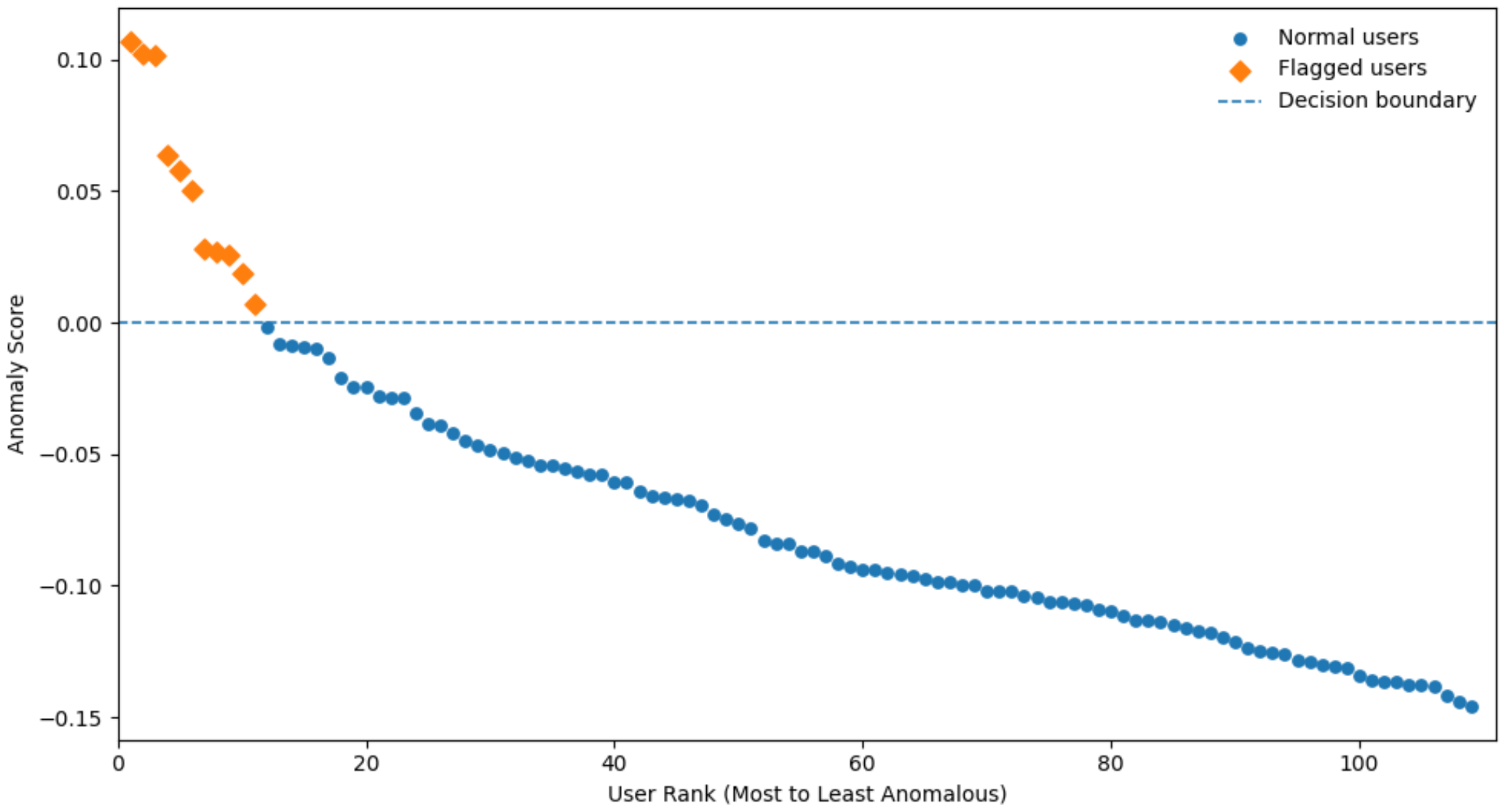

*Figure 2. Ranking of field representatives based on Isolation Forest anomaly scores. Positive scores indicate users flagged as anomalous under the primary contamination setting of 0.10; the dashed line denotes the model decision boundary.*

## 4.2 Sensitivity and Stability of Detected Anomalies

The sensitivity analysis produced 6, 9, 11, 14, and 17 flagged users at contamination values of 0.05, 0.075, 0.10, 0.125, and 0.15, respectively. More importantly, six users were flagged under all five settings, three additional users were flagged under four settings, and two were flagged under three settings. Thus, a core group of highly anomalous users remained stable despite changes in the screening threshold.

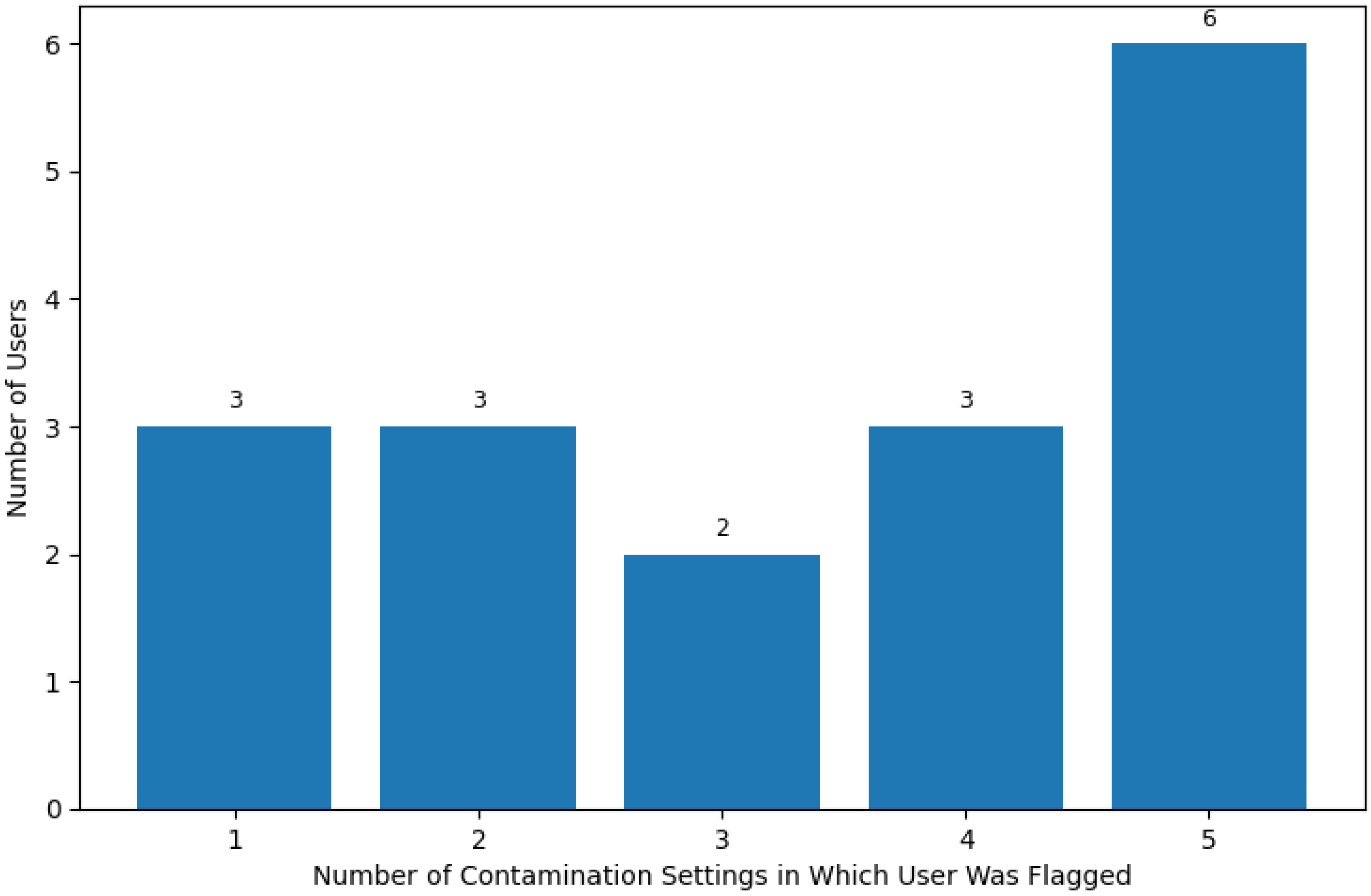

*Figure 3. Stability of anomaly detection across five Isolation Forest contamination settings from 0.05 to 0.15. Six users were consistently flagged under all evaluated settings.*

## 4.3 Behavioral Characteristics of Flagged Users

To characterize the users identified by the primary model, the mean values of the final features were compared between the 11 flagged users and the 98 users classified as normal. Because the variables were measured on different scales, group means were compared after standardization. For feature j, the reported standardized mean difference was calculated as the mean standardized value among flagged users minus the corresponding mean among normal users:

$$\Delta j = mean(zj \mid flagged) - mean(zj \mid normal)$$

The largest positive differences were observed for repeated-driver count (1.65), number of mock-location days (1.51), presence of a fake-GPS application (1.35), and number of mock-location detections (1.25). Repeated-driver indication (1.14), non-economy ride usage (0.90), and average ride cost (0.81) also showed notable positive differences. These results indicate that the flagged group was distinguished primarily by a combination of transportation-related and location-manipulation indicators rather than by visit volume alone.

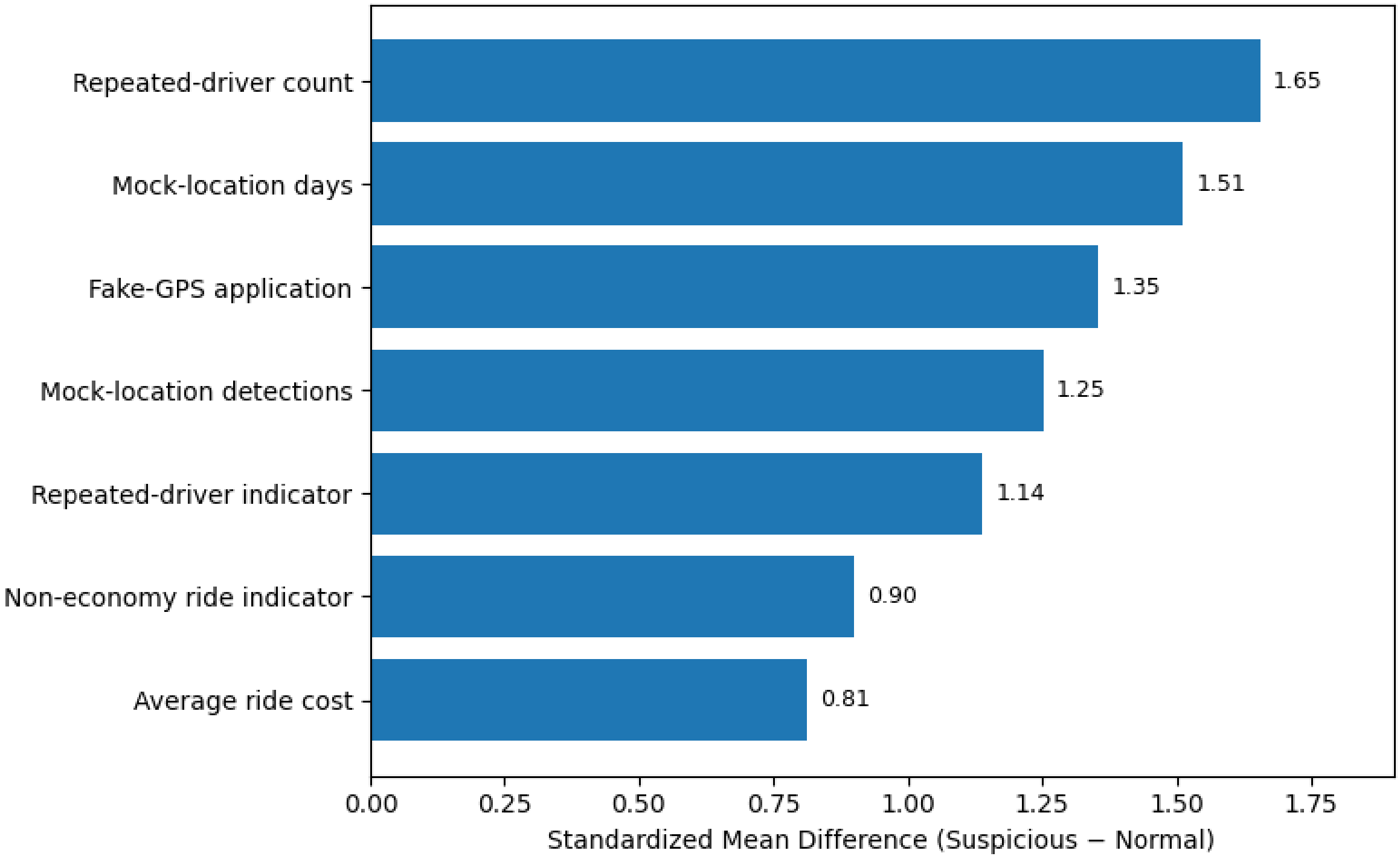

*Figure 4. Standardized mean differences in the main behavioral and operational features between users flagged by Isolation Forest and users classified as normal. Positive values indicate higher standardized means among flagged users.*

## 4.4 Managerial Validation of Flagged Cases

Following anomaly screening, all 11 users flagged under the primary contamination setting were subjected to further managerial and operational investigation. Nine of the 11 cases were subsequently confirmed as fraudulent, corresponding to an expert confirmation rate of 81.82% among reviewed flagged cases. The remaining two cases were not confirmed as fraud based on the evidence available at the time of review.

| Validation measure | Result |
| --- | --- |
| Total analyzed users | 109 |
| Users flagged by Isolation Forest (contamination = 0.10) | 11 (10.09%) |
| Flagged users confirmed after further investigation | 9 |
| Flagged users not confirmed | 2 |
| Expert confirmation rate among reviewed flagged users | 81.82% |

*Table 1. Managerial and expert validation of users flagged by the primary Isolation Forest model.*

This 81.82% value should not be interpreted as overall model accuracy or population-level precision because the 98 non-flagged users were not exhaustively labeled. It instead describes the proportion of model-prioritized cases that were confirmed after targeted review. The result nevertheless provides practical evidence that the screening stage concentrated managerial attention on a small subset with a high rate of subsequently verified fraud.

## 4.5 Confirmed Fraud Patterns

The follow-up investigations revealed two recurring forms of confirmed fraudulent behavior. These patterns provide qualitative interpretation of the quantitative anomaly-detection results and illustrate why the model should be combined with multi-source evidence.

### 4.5.1 Pattern I: Manipulation of Transportation and Location Evidence

One confirmed pattern involved a representative whose transportation history showed unusually repeated use of the same driver together with travel options and waiting-related settings that increased recorded trip costs. Further review identified historical evidence of location-spoofing applications on the organizational device. Although each signal could be ambiguous in isolation, their combination supported a stronger investigation of manipulated field activity and highlighted the direct financial implications of suspicious transportation behavior.

#### 4.5.2 Pattern II: Hybrid Fraud Across Operational Systems

A second confirmed pattern involved coordinated inconsistencies across device, transportation, and visit records. Device evidence indicated use of location-spoofing software, while transportation records contained trips whose distance, duration, and timing were difficult to reconcile. Managerial field verification of a reported visit subsequently found that the representative did not attend the stated center even though both a visit and a transportation record were recorded for the relevant period. The case illustrates how individually plausible records can form an implausible account when evaluated together.

| Fraud pattern | Main evidence | Why multi-source review mattered | Organizational consequence |
| --- | --- | --- | --- |
| Transportation and location manipulation | Repeated-driver behavior; cost-increasing ride patterns; location-spoofing evidence | No single indicator was sufficient on its own | Potentially inflated travel cost and distorted performance evaluation |
| Hybrid multi-system fraud | Location manipulation; inconsistent travel characteristics; reported visit contradicted by field verification | Separate systems contained apparently plausible records | False market coverage and potentially unjustified expense or incentive allocation |

*Table 2. Summary of the two confirmed fraud patterns and their operational implications.*

### 4.6 Operational Implications

The results suggest that the principal value of the framework is not automatic fraud classification but more efficient allocation of investigative effort. Instead of manually reviewing all 109 representatives with equal intensity, the primary model reduced the first-stage review set to 11 users. Nine of those cases were subsequently confirmed, indicating that anomaly ranking can help focus managerial attention where supporting evidence is more likely to be found. The potential financial implications include transportation reimbursements and incentive payments associated with field activities that were not genuinely completed. The broader operational implications concern data quality: false visits can distort measures of market coverage, employee performance, sales planning, and resource allocation. Accordingly, improved screening can support both cost control and the reliability of downstream managerial analysis.

The proposed investigation sequence is therefore: expert-informed feature definition → user-level feature construction → data-driven feature screening → anomaly detection and ranking → multi-source evidence review → managerial confirmation. Human judgment remains essential at the final stage because unusual behavior can have legitimate explanations and because the anomaly model does not establish intent.

### 4.7 Limitations

Several limitations should be considered. First, the study is based on a single pharmaceutical company and a relatively small population of 109 representatives, which limits statistical generalization. Second, complete fraud labels were not available for the full population; only the 11 users flagged under the primary model were subjected to the structured validation reported here. Consequently, false negatives among non-flagged users cannot be quantified, and supervised metrics such as recall and overall accuracy cannot be estimated. Third, the contamination parameter influences the number of alerts, although the sensitivity analysis showed a stable core of repeatedly flagged users. Finally, some operational indicators may be company-specific and should be re-evaluated before transferring the framework to another organization.

## 5. Conclusion

This study developed a multi-source, user-level fraud-screening framework for pharmaceutical field operations using expert-informed feature engineering and unsupervised machine learning. From 20 candidate indicators, data-driven screening retained 17 features for Isolation Forest analysis of 109 representatives. Under the primary contamination setting of 0.10, 11 users were flagged; six remained anomalous across all five sensitivity settings, and subsequent managerial investigation confirmed fraud in 9 of the 11 reviewed cases (81.82%). The confirmed cases demonstrated that suspicious behavior can emerge through combinations of transportation, device, visit, and mock-location evidence rather than through a single indicator.The findings support Isolation Forest as a practical screening and prioritization tool when complete fraud labels are unavailable. Its output should not be treated as an automatic accusation: the strongest use of the model is to reduce the review space, organize evidence, and direct human investigation toward higher-risk cases. Future work should evaluate the framework on larger historical datasets, obtain broader validation labels for both flagged and non-flagged users, and examine whether explainable case-level risk summaries can further improve continuous fraud monitoring.

## Data and Code Availability

The operational dataset used in this study contains confidential employee and company information and cannot be made publicly available. An anonymized description of the feature-construction and modeling pipeline, together with reproducible analysis code that does not expose proprietary records, is intended to be released in a public repository. Repository link: GitHub